\documentclass[trackchanges,twocolumn,numbers]{aastex701}

\usepackage{amsmath}
\usepackage{multirow}
\usepackage{adjustbox}
\usepackage{graphicx}
\usepackage{comment}
\usepackage{float}
\usepackage{placeins}
\usepackage{enumitem}
\def\hii{\mbox{H\,{\sc ii }}}

\begin{document}

\title{A Multiwavelength View of Clustered Massive Star Formation in RAFGL2591}

\author[0000-0001-9716-5319]{A.G. Cheriyan}
\email{amalgeorgecheriyan@gmail.com}
\affiliation{Indian Institute of Space Science and Technology \\
 Thiruvananthapuram 695547, India}

\author[0000-0002-3477-6021]{S. Vig}
\email{sarita@iist.ac.in}
\affiliation{Indian Institute of Space Science and Technology \\
 Thiruvananthapuram 695547, India}

\author[0009-0009-6941-7131]{Arun Seshadri}
\email{arun.seshadri95@gmail.com}
\affiliation{Indian Institute of Space Science and Technology \\
 Thiruvananthapuram 695547, India}


\begin{abstract}

We present a multiwavelength study of the massive star-forming region RAFGL2591 by utilizing GMRT low frequency radio continuum observations with archival VLA, UKIRT, and \textit{Herschel} data. RAFGL2591 hosts a cluster of young \hii regions (VLA~1-5), and the deeply embedded massive protostar VLA~3 drives an extended east-west protostellar jet. We use the GMRT 1280 MHz radio observations to characterize the physical properties of the associated \hii regions and compare the derived properties with those reported from previous VLA studies. Using the available data, we construct a spectral energy distribution of the massive protostar VLA~3 to characterise its properties and plausible evolutionary stage. The SED modelling estimates a stellar mass of $\sim 26~M_\odot$, a bolometric luminosity of $\sim 9.20 \times 10^{4}~L_\odot$, and a stellar temperature of $\sim8020$ K. The far-infrared dust emission from \textit{Herschel} provides a view of the large-scale molecular environment associated with RAFGL2591. These observations are used to derive the dust temperature and column density distribution of the molecular cloud. We construct the probability distribution function from the column density map (N-PDF). The N-PDF exhibits a log-normal component followed by two power-law tails at higher column densities, clearly indicating a transition from turbulence-dominated gas to gravitational collapse. These findings establish RAFGL2591 as a site for investigating the interplay among turbulence, gravity, accretion, and stellar feedback in the formation of massive stars.

\end{abstract}


\section{Introduction} \label{sec:Introduction}

\begin{figure*}
    \centering
    \includegraphics[width=0.9\linewidth]{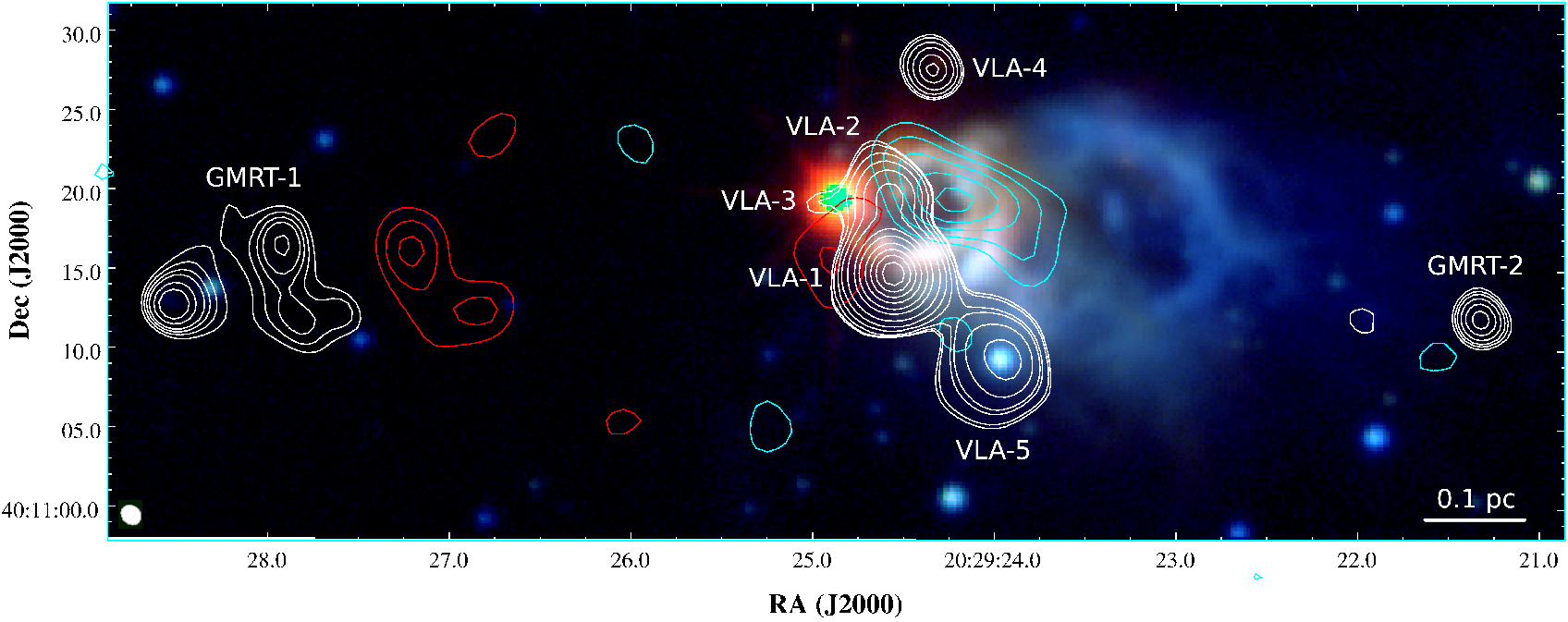}
    \caption{The UKIRT Infrared Deep Sky Survey (UKIDSS) three-colour composite image of the RAFGL2591 region with J ($1.24~\mu$m) in blue, H ($1.63~\mu$m) in green, and K ($2.18~\mu$m) in red. The white contours represent the 1280~MHz radio emission and are at the following intensity levels: 0.09, 0.15, 0.25, 0.40, 0.70, 1.0, 2.0, 4.0, 8.0, 12, and 16~mJy/beam, where the beam size is $1''.8 \times 1''.5$ (shown as a white ellipse in the lower-left corner). The red and cyan contours represent the observed CO outflow from \citet{2013A&A...551A..43J}.}
    \label{fig:1}
\end{figure*}


Massive stars ($M \gtrsim 8\,M_\odot$) play a fundamental role in the evolution of galaxies and shape the interstellar medium (ISM) by injecting enormous amounts of energy and momentum through radiation, stellar winds, and supernova explosions \citep{2014prpl.conf..149T}. Despite their astrophysical significance, the formation of massive stars remains an open problem \citep{1987ARA&A..25...23S,2002ApJ...569..846Y,2014prpl.conf..149T}. Their formation is complicated by the fact that they evolve rapidly, reaching the zero-age main sequence (ZAMS) while still accreting mass, and are deeply embedded in their natal molecular clouds during the early stages of evolution. 

A key phase in the evolution of massive protostars is marked by the emergence of \hii regions. The evolutionary sequence of \hii regions begins with hypercompact (HC) \hii regions, followed by the ultra-compact (UC), compact, and classical extended \hii regions \citep{1989ApJS...69..831W,2007ARA&A..45..481Z}. The youngest of these regions are deeply embedded within molecular clouds, and often remain undetectable in the optical bands due to high extinction \citep{2003ARA&A..41...57L}. Radio free-free emission and thermal infrared radiation, however, allow us to probe these early phases effectively \citep{2006A&A...453.1003T}.

Another key observational signature of ongoing star formation is the presence of bipolar outflows and jets \citep{2007ApJ...660..479B}. While well established in the context of low-mass star formation, the existence of such jets in massive protostars has been confirmed using a variety of tracers \citep{2016ARA&A..54..491B}. These jets, believed to be launched via magneto-centrifugal processes from the innermost regions of the accretion disk, play a crucial role in regulating angular momentum and enabling accretion by creating cavities through which radiation can escape \citep{2018A&ARv..26....3A}.

The coexistence of \hii regions and protostellar jets in the earliest stages of massive star formation provides valuable insight into the relation between accretion and feedback \citep{2022A&A...663A...6V}. While the ionizing radiation attempts to disrupt the surrounding envelope, the outflows may facilitate continued growth by carving escape channels and limiting the impact of radiative pressure \citep{2019FrASS...6...54P}. Understanding this balance is essential for constructing models of massive star formation. In this work, we investigate the early evolutionary stages of massive stars by examining the properties of their associated \hii regions and jet activity, in the massive star-forming region RAFGL2591.

RAFGL2591 is a high-mass star-forming region located in the Cygnus-X complex at a distance of 3.33~kpc \citep{2012A&A...539A..79R}. The region harbours a cluster of protostars that give rise to multiple \hii regions and associated outflows \citep{2003ApJ...589..386T,2019A&A...631A.142G}. In the near-infrared $K$-band, several loop-like structures are observed towards the west of RAFGL2591. These are plausibly outflow cavities formed as a result of episodic mass ejections that have entrained the surrounding material \citep{1992ApJ...391..710T,2004ApJ...612..342A}. A three-colour composite image of the region using $J$ (1.2~$\mu$m), $H$ (1.6~$\mu$m), and $K$ (2.1~$\mu$m) bands from the United Kingdom Infrared Telescope (UKIRT) is shown in Figure~\ref{fig:1}. Shocked H$_2$ emission knots and Herbig–Haro (HH) objects traced in the [S\,\textsc{ii}] line have also been observed along the outflow direction \citep{1992A&A...262..229P,1992ApJ...391..710T}. In the radio domain, several compact sources have been identified with the VLA \citep{2013A&A...551A..43J,2012ApJ...745..191S}. These sources are designated as VLA~1 to VLA~5, where VLA~1, 2, 4, and 5 are classified as \hii regions. VLA~4 and VLA~5 are also associated with infrared counterparts \citep{2003ApJ...589..386T,2013A&A...551A..43J}. VLA~3 is a massive hot core with a mass of $\sim40$~$M_\odot$ at 1.3~mm \citep{2018A&A...617A.100B}. VLA 3 exhibits a morphology consistent with a compact core plus a collimated jet, whose lobes are observed in the E-W direction \citep{2013A&A...551A..43J}. These jet lobes, designated as GMRT-1 and GMRT-2, exhibit a slight bending of the jet axis by $\sim20^\circ$ \citep{2023MNRAS.525.2172C}. The orientation of this jet aligns with the large-scale CO outflow, confirming VLA~3 as the primary driving source \citep{1995JRASC..89..173H,2013A&A...551A..43J}. 

Our primary objective is to characterize the H,{\sc ii} regions and the massive protostar using multi-wavelength observations and investigate the large-scale molecular environment of the region. The structure of this paper is as follows: Section~\ref{sec:Observations} describes the observational data and reduction process. In Section~\ref{sec:Results}, we present our results, which are interpreted and discussed in Section~\ref{sec:Discussion}. Finally, a summary of our conclusions is provided in Section~\ref{sec:Conclusion}.

\section{Observations and Archival Data} \label{sec:Observations}

\subsection{Radio continuum observations using GMRT} \label{Radio continuum observations}

Low radio frequency observation of the star-forming region RAFGL2591 was carried out in Band~5 (1050–1450~MHz) using the Giant Metrewave Radio Telescope (GMRT), located near Pune, India, in May 2022. The GMRT consists of 30 antennas, each 45~m in diameter, arranged in a Y-shaped configuration. Twelve antennas are distributed randomly within a central region of approximately $1 \times 1$~km$^2$, while the remaining 18 antennas are placed along three arms, each extending up to 14~km \citep{1991CSci...60...95S}. The shortest and longest baselines are 105~m and 25~km, respectively, enabling simultaneous mapping of both compact and extended structures. Additional details regarding the observational setup and data reduction procedures are given in \citet{2023MNRAS.525.2172C}. The final synthesized beam sizes are $7''.6 \times 6''.2$, $7''.0 \times 5''.2$, and $1''.8 \times 1''.5$ at 325, 610, and 1280~MHz, respectively. The corresponding rms noise levels in the final images are 80, 60, and $40~\mu\mathrm{Jy~beam^{-1}}$ at 325, 610, and 1280~MHz, respectively.

\subsection{Archival data sets} \label{Archives}
\subsubsection{8.3~GHz radio map from the VLA archive}

The 8.3~GHz radio continuum map of the region was obtained from the National Radio Astronomy Observatory (NRAO) Very Large Array (VLA) archive.\footnote{\url{https://science.nrao.edu/facilities/vla/archive}} The region was observed in July 2007  using all 27 VLA antennas in the A configuration.The retrieved data were calibrated and reduced using CASA 6.7 version following the standard calibration and imaging tasks. The imaging was carried out using multi-scale CLEAN deconvolution with Briggs weighting with a robust parameter of $0.5$. The resulting radio map has a synthesized beam size of $0\farcs43 \times 0\farcs40$, and an rms noise level of $\sim30~\mu$Jy~beam$^{-1}$. This VLA data were used in conjunction with the GMRT maps to study the ionized emission associated with RAFGL2591.

\subsubsection{Near-infrared data from UKIRT}

We have utilized $J$ ($1.25~\mu$m), $H$ ($1.65~\mu$m), and $K$-band ($2.20~\mu$m) data from the Galactic Plane Survey (GPS) of the UKIRT Infrared Deep Sky Survey (UKIDSS), which provides a spatial resolution of $\sim$1$''$ and $5\sigma$ limiting magnitudes of $J = 19.77$~mag, $H = 19.00$~mag, and $K = 18.05$~mag \citep{2006MNRAS.372.1227D,2008MNRAS.391..136L}.

\subsubsection{Far-infrared data from the Herschel Space Observatory}

Far-infrared (FIR) images of the region were obtained from the Herschel Infrared Galactic Plane Survey (Hi-GAL; \citealt{2010PASP..122..314M}) through the ESA Herschel Science Archive. We used Level-3 mosaic products of the Spectral and Photometric Imaging Receiver (SPIRE) at 250, 350, and 500~$\mu$m, and of the Photodetector Array Camera and Spectrometer (PACS) at 70 and 160~$\mu$m. The images were scanned in parallel mode and calibrated using the \textit{Herschel} Interactive Processing Environment (HIPE). The angular resolutions of the images are $6''$, $12''$, $18''$, $24''$, and $36''$ at 70, 160, 250, 350, and 500~$\mu$m, respectively.

\begin{figure*}
    \centering
    \includegraphics[width=0.9\linewidth]{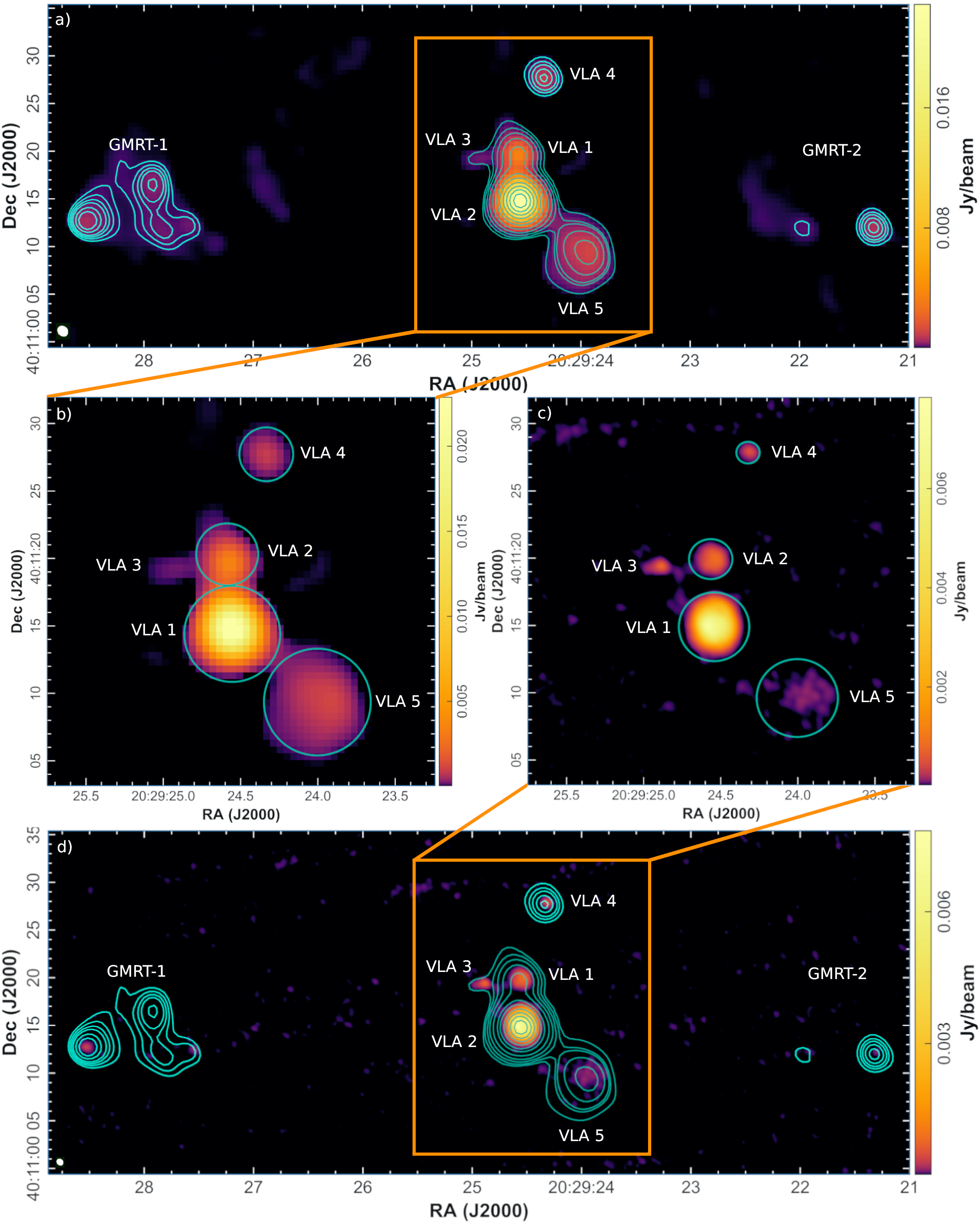}
    \caption{(a) Radio map of the RAFGL2591 region at 1280 MHz using the GMRT, displaying the VLA sources (VLA 1-5) and the E-W jet lobes GMRT-1 and GMRT-2. (b) Zoomed in view of the VLA sources at 1280 MHz. The cyan circles show the apertures used for extracting flux for the calculations. (c) Zoomed in view of the VLA sources at 8.3 GHz using the VLA. The cyan ellipses show the apertures used for extracting flux for the calculations. (d) Radio map of the RAFGL2591 region at 8.3 GHz using the VLA. The colour bar is shown towards the right for all the images.}
    \label{fig:2}
\end{figure*}


\section{Results} \label{sec:Results}
\subsection{Emission from ionized gas} \label{sec:emission from ionized gas}

The radio continuum emission towards the RAFGL2591 region observed at 1280~MHz using GMRT and 8.3~GHz using VLA is shown in Figure~\ref{fig:2}. We observe a cluster of compact ionised regions, labelled VLA~1 through VLA~5 at both frequencies, in accordance with previous studies \citep{1984ApJ...287..334C,2003ApJ...589..386T,2013A&A...551A..43J,2023MNRAS.525.2172C}. The flux densities of these sources were estimated by defining elliptical apertures around each source, with aperture dimensions determined through visual inspection. The associated uncertainties in the flux density measurements were estimated using the expression, $\sqrt{\left(2\sigma \sqrt{\theta_{\mathrm{src}}/{\theta_{\mathrm{bm}}}}\right)^2 + (2~\delta{F})^2}$, where $\sigma$ is the rms noise in the image, $\theta_{bm}$ is the synthesized beam size, and $\theta_{src}$ denotes the source size \citep{2013ApJ...766..114S}. A $5\%$ uncertainty ($\delta{F}$) in flux calibration was adopted for the GMRT observations \citep{2007MNRAS.374.1085L}. The integrated flux densities for each source are summarised in Table~\ref{Tab:1}.

To estimate the physical parameters of the ionized gas associated with the \hii regions, we have utilized the expressions provided by \citet{2016A&A...588A.143S} to derive the Emission Measure, Electron number density and Lyman-continuum photon rate:

\begin{equation}\label{eq:1}
\begin{split}
EM~(\mathrm{pc~cm^{-6}}) =\ & 3.217 \times 10^7 
\left( \frac{F_\nu}{\mathrm{Jy}} \right) 
\left( \frac{T_e}{\mathrm{K}} \right)^{0.35} \\
& \times \left( \frac{\nu}{\mathrm{GHz}} \right)^{0.1}
\left( \frac{\theta_{\mathrm{source}}}{\mathrm{arcsec}} \right)^{-2}
\end{split}
\end{equation}

\begin{equation}\label{eq:2}
\begin{split}
n_e\ (\mathrm{cm^{-3}}) =\ & 2.576 \times 10^6 
\left( \frac{F_\nu}{\mathrm{Jy}} \right)^{0.5}
\left( \frac{T_e}{\mathrm{K}} \right)^{0.175} \\
& \left( \frac{\nu}{\mathrm{GHz}} \right)^{0.05}  \left( \frac{\theta_{\mathrm{source}}}{\mathrm{arcsec}} \right)^{-1.5}
\left( \frac{D}{\mathrm{pc}} \right)^{-0.5}
\end{split}
\end{equation}

\begin{equation}\label{eq:3}
\begin{split}
N_{\mathrm{Ly}}\ (\mathrm{s^{-1}}) =\ & 4.771 \times 10^{42}
\left( \frac{F_\nu}{\mathrm{Jy}} \right)
\left( \frac{T_e}{\mathrm{K}} \right)^{-0.45}
\left( \frac{\nu}{\mathrm{GHz}} \right)\\
& \left( \frac{D}{\mathrm{pc}} \right)^2
\left( \frac{D}{\mathrm{pc}} \right)^{-0.5}
\end{split}
\end{equation}

Here, $F_\nu$ is the integrated flux density of the ionized region, $T_e$ is the electron temperature, $\nu$ is the observing frequency, $\theta_{source}$ is the angular diameter of the \hii region, and $D$ is the distance to the region. Based on the 1280~MHz GMRT data, we have estimated the electron density, emission measure, Lyman continuum photon flux and spectral types associated with the \hii regions are listed in Table~\ref{Tab:1}. The ZAMS spectral types are inferred from \citet{1973AJ.....78..929P}. From the Lyman continuum fluxes, the ionizing sources of VLA~1, VLA~2, VLA~4 and VLA~5 are inferred to be massive stars with approximate stellar masses of 15~M$_{\odot}$, 12~M$_{\odot}$, 9~M$_{\odot}$, and 9~M$_{\odot}$, respectively \citep{2011MNRAS.416..972D}. The spectral types are consistent with the earlier estimates using VLA 8.3~GHz data \citep{2013A&A...551A..43J}.

To estimate the dynamical ages of the H\,\textsc{ii} regions, we adopt the classical expansion model of \citet{1978JRASC..72..349S} and \citet{1980pim..book.....D}. In this model, an H\,\textsc{ii} region initially forms as a Strömgren sphere and subsequently expands into the surrounding neutral medium owing to the pressure difference between the ionized and neutral gas. The dynamical age ($t_{\mathrm{dyn}}$) of an expanding H\,\textsc{ii} region is given by

\begin{equation}
\label{eq:5}
t_\mathrm{dyn} =
\frac{4}{7}
\frac{R_\mathrm{St}}{C_\mathrm{HII}}
\left[
\left(
\frac{R_\mathrm{if}}{R_\mathrm{St}}
\right)^{7/4}
-1
\right],
\end{equation}

where $R_{\mathrm{if}}$ is the observed radius of the H\,\textsc{ii} region which is derived from the deconvolved angular sizes at 8.3~GHz, $R_{\mathrm{St}}$ is the Strömgren radius, and $C_{\mathrm{HII}}$ is the isothermal sound speed in the ionized gas which is taken as $10~\mathrm{km~s^{-1}}$. The Strömgren radius $R_{\mathrm{St}}$ is calculated as

\begin{equation}
\label{eq:4}
R_\mathrm{St}
=
\left[
\frac{3N_\mathrm{Ly}}
{4\pi n_{\mathrm{H},0}^{2}\alpha_B}
\right]^{1/3},
\end{equation}

where $N_{\mathrm{Ly}}$ is the Lyman continuum photon emission rate of the ionizing source, $n_{\mathrm{H},0}$ is the initial ambient hydrogen number density, which is estimated from the column density map (see Section~\ref{sec3.2}), and $\alpha_B$ is the case-B hydrogen recombination coefficient. Following \citet{1997ApJ...489..284K}, we adopt

\begin{equation}
\alpha_B
=
2.6\times10^{-13}
\left(
\frac{10^{4}~\mathrm{K}}{T_{e}}
\right)^{0.7}
~\mathrm{cm^{3}~s^{-1}},
\end{equation}

and assume an electron temperature of $T_{e} = 10^{4}$~K. Substituting these values into the above equations yields the dynamical ages ranging from $\sim 10^{3}$ to $10^{4}$ yrs (See Table~\ref{Tab:1}). The inferred dynamical ages suggest that the compact \hii regions are in the earliest phases of their evolution, comparable to those of ultracompact \hii regions \citep{2002ARA&A..40...27C}. Classical expansion models indicate that an ultracompact \hii region typically takes a timeline of the order of $\sim10^{4}$~yr to expand against the pressure of the dense molecular material in which it is embedded \citep{1989IAUS..135P.195C}. It should be emphasized, however, that these values represent first-order approximations. The assumption of expansion into a homogeneous medium is a simplification; in reality, the surrounding environment is likely clumpy and inhomogeneous, which may affect the accuracy of the derived ages.

\begin{table*}[ht]
    \caption{Details of VLA sources in RAFGL2591 at 1280~MHz and 8.3~GHz, including the flux densities and derived parameters.}
    \label{Tab:1}
    \centering
    \begin{tabular}{ccccccccccc}
        \hline
        \multirow{2}{*}{Source} &
        Frequency &
        $\theta_{\mathrm{src}}$ &
        Size &
        Int. flux density &
        EM ($10^6$) &
        $n_e$ ($10^3$) &
        log($N_{\mathrm{Ly}}$) &
        $R_{\mathrm{st}}$ &
        $t_{\mathrm{dyn}}$ &
        Spectral Type\\
        
        & (MHz) & (arcsec) & (pc) & (mJy) &
        (pc\,cm$^{-6}$) &
        (cm$^{-3}$) &
        (s$^{-1}$) &
        (pc) &
        (Myr) & (ZAMS) \\
        \hline
        
VLA~1 & 1280 & 3.4 & 0.054 & $81.1 \pm 7.9$ & $3.16$ & $5.35$ & $46.39$ & - & - & B0.5 \\
       & 8300 & 2.4 & 0.038 & $0.50 \pm 0.04$ & $7.28$& $9.70$ & $46.44$ & 0.058 & 0.017 & B0.5 \\

VLA~2 & 1280 & 2.1 & 0.034 & $8.2 \pm 0.8$ & $8.36$ & $3.50$ & $45.39$ & - & - & B1\\
       & 8300 & 1.3 & 0.021 & $0.50 \pm 0.04$ & $1.12$ & $5.07$ & $45.13$ & 0.021 & 0.001 & B1\\

VLA~4 & 1280 & 1.8 & 0.029 & $1.4 \pm 0.1$ & $0.20$ & $1.86$ & $44.62$ & - & - & B2\\
       & 8300 & 0.7 & 0.011 & $0.50 \pm 0.04$ & $0.65$ & $5.25$ & $44.38$ & 0.012 & 0.001 & B2\\

VLA~5 & 1280 & 3.8 & 0.061 & $8.1 \pm 0.7$ & $0.25$ & $1.43$ & $45.39$ & - & - & B1\\
       & 8300 & 2.0 & 0.032 & $6.2 \pm 0.6$ & $0.20$ & $1.78$ & $44.74$ & 0.015 & 0.021 & B2\\
\hline
    \end{tabular}
\end{table*}

\begin{figure*}
    \centering
    \includegraphics[width=\linewidth]{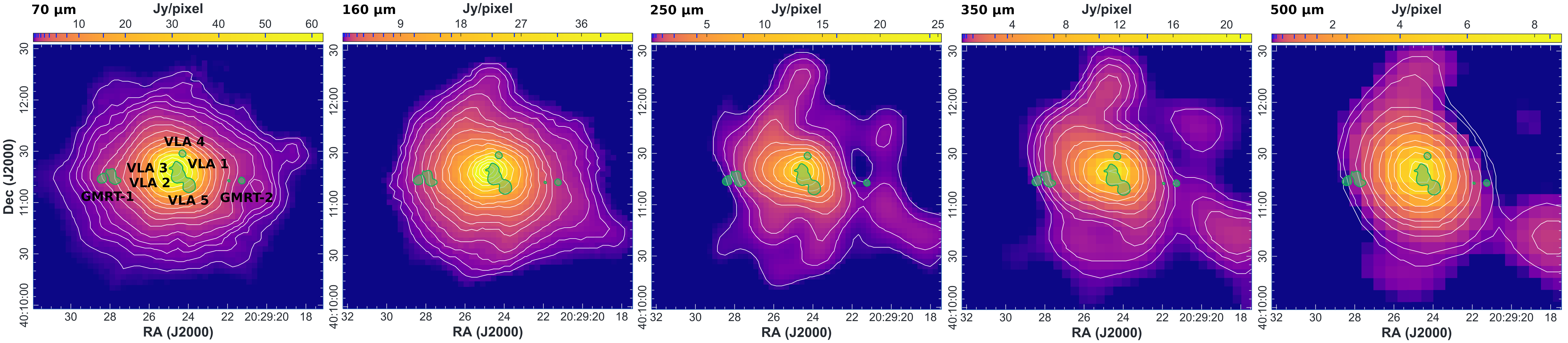}
    \caption{Far-infrared continuum maps of the RAFGL2591 region obtained with \textit{Herschel}/PACS at 70 and 160~$\mu$m, and \textit{Herschel}/SPIRE at 250, 350, and 500~$\mu$m. The cyan shaded region shows the 1280~MHz GMRT radio continuum emission, highlighting the spatial association between the compact H\,\textsc{ii} regions and the dense dust emission. The white contours show the \textit{Herschel} contours, and the contour levels are marked in blue in the colourbar.}
    \label{fig:3}
\end{figure*}


\begin{figure}
    \centering
    \includegraphics[width=0.95\linewidth]{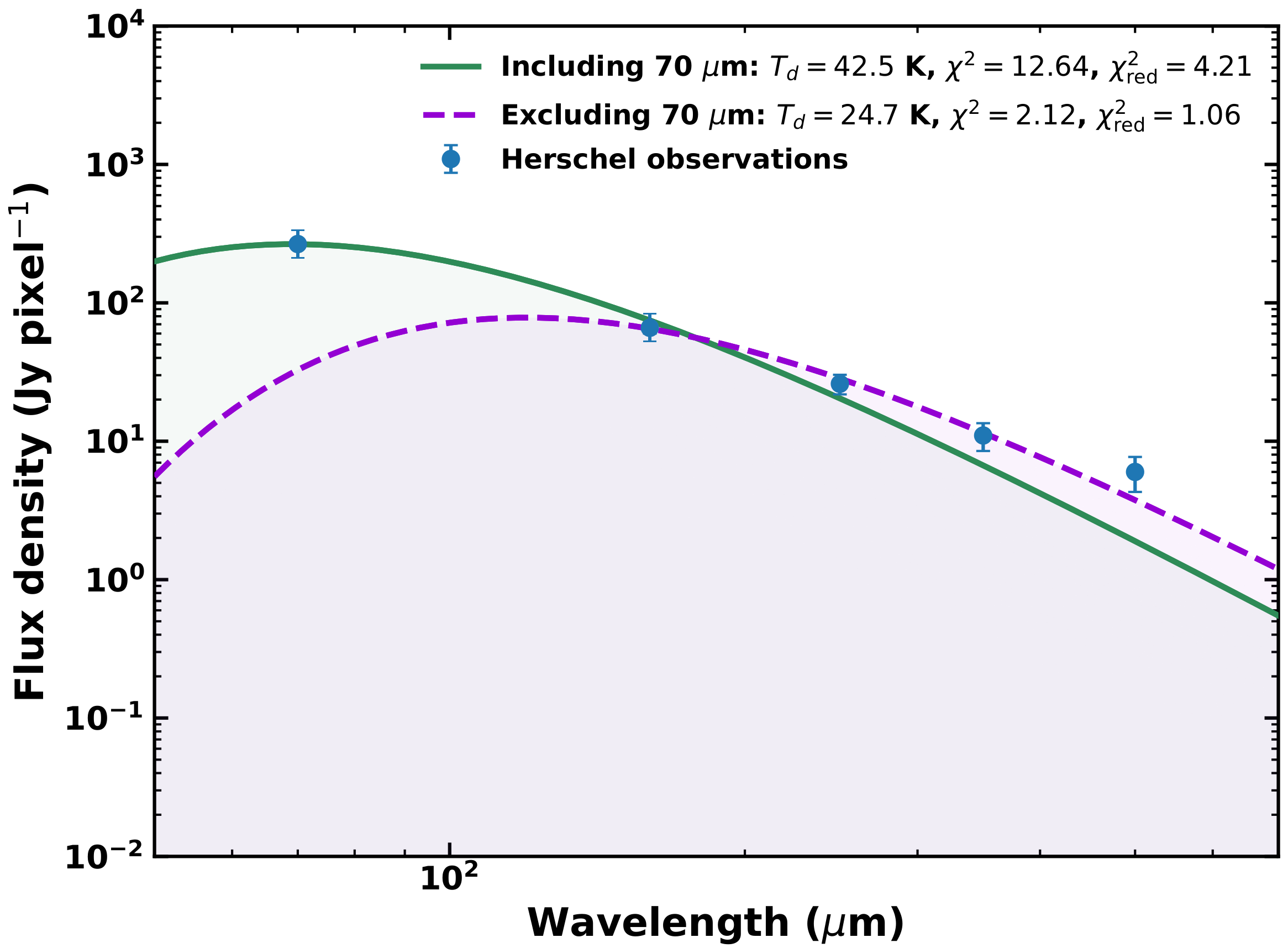}
    \caption{Example of modified blackbody fits to the Herschel data for the peak emission pixel in the map. The observed flux densities are fitted with a single-temperature dust model using the $70-500~\mu$m data (green) and the $160-500~\mu$m data (violet).}
    \label{fig:4}
\end{figure}


\begin{figure*}
    \centering
    \includegraphics[width=0.9\linewidth]{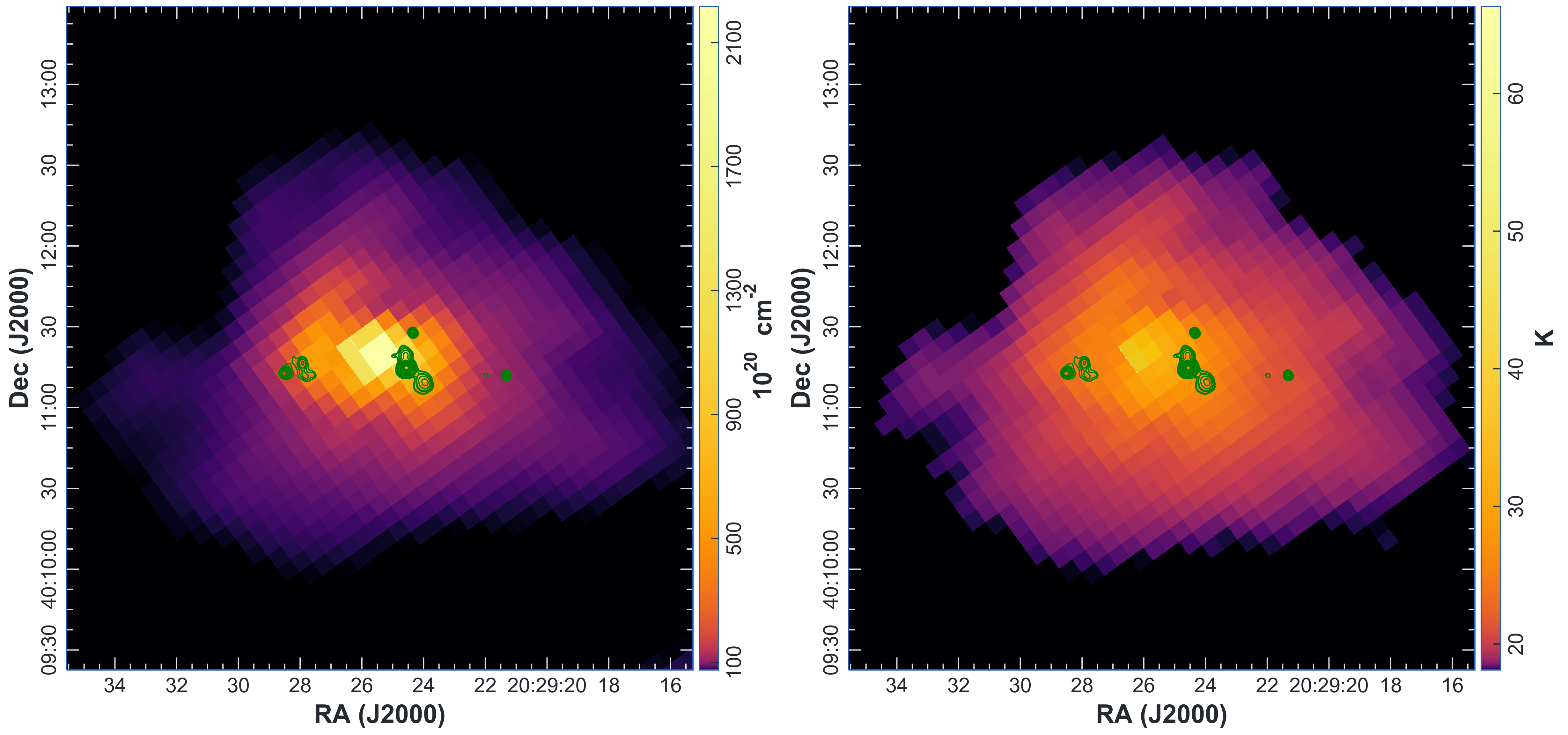}
    \caption{ Results from modified blackbody fitting to the Herschel data. (Left) Column density map ($N_{\mathrm{H}_2}$), (Right) Dust temperature map ($T_{\mathrm{d}}$). The contours correspond to the 1280 MHz GMRT radio continuum emission.}
    \label{fig:5}
\end{figure*}


\subsection{Emission from dust}\label{sec3.2}

To investigate the dust properties of the region, we have utilized Herschel observations at 70, 160, 250, 350, and 500~$\mu$m (see Figure~\ref{fig:3}). The emission is dominated by a bright central condensation that coincides with the radio continuum at all wavelengths, indicating that the ionized gas is deeply embedded within the dense molecular core. The 70~$\mu$m emission is compact and traces warm dust heated by the embedded massive protostars, whereas the emission becomes more extended toward longer wavelengths, revealing the cold dust envelope surrounding the central cluster. At 250, 350 and 500 $\mu$m, the extended envelope becomes increasingly prominent. The dust is distributed over parsec scales and exhibits a morphology of filamentary and diffuse structures extending primarily toward the north and south. These images were used to derive the dust temperature and column density maps through spectral energy distribution (SED) fitting with a modified blackbody function. The fitting procedure follows \citet{2011A&A...535A.128B} and \citet{2015MNRAS.447.2307M}, and is based on the following equations.

\begin{equation}\label{eq:bb_fit}
S_\nu(\nu) - I_\mathrm{bg}(\nu) = B_\nu(\nu, T_d)~\Omega \left( 1 - e^{-\tau_\nu} \right)
\end{equation}

where $S_{\nu}(\nu)$ is the observed flux density, $I_{bg}(\nu)$ is the background flux, $B_{\nu}(\nu,T_{d})$ is the Planck function evaluated at dust temperature $T_{d}$, and $\Omega$ is the solid angle subtended by a single pixel ($14''\times14''$ in this case). The optical depth $\tau_{\nu}$ is given by:

\begin{equation}\label{eq:tau}
\tau_\nu = \mu_{\mathrm{H}_{2}}m_{\mathrm{H}} \kappa_\nu  N(\mathrm{H}_2)
\end{equation}

Here, $\mu_{H_{2}}$ = $2.8$ is the mean molecular weight per hydrogen molecule \citep{2008A&A...487..993K}, $m_H$ is the mass of a hydrogen atom, $\kappa_{\nu}$ is the dust opacity, and $N(H_{2})$ is the column density of molecular hydrogen. The dust opacity is given as:

\begin{equation}\label{eq:kappa}
\kappa_\nu = 0.1 \left( \frac{\nu}{1000~\mathrm{GHz}} \right)^\beta \quad \mathrm{cm}^2~\mathrm{g}^{-1}
\end{equation}

where $\beta$ is the dust emissivity spectral index. We consider a constant value of $\beta=2$ across the far-infrared wavelength range under consideration \citep{1983QJRAS..24..267H}. This is because the dust temperature ($T_{\rm d}$) and dust emissivity spectral index ($\beta$) are found to be partially degenerate \citep{2009ApJ...696..676S}. To examine the validity of this assumption, we compared modified blackbody fits with $\beta$ fixed at 2 and with $\beta$ treated as a free parameter. The Akaike Information Criterion (AIC) comparison favours the fixed-$\beta$ model, indicating that allowing $\beta$ to vary does not provide a sufficient improvement in the fit to justify the additional free parameter. Furthermore, the fitted $T_{\rm d}$ and $\beta$ values exhibit an anticorrelation, consistent with the intrinsic temperature–emissivity spectral index degeneracy reported in previous studies \citep{2009ApJ...696..676S, 2012ApJ...752...55K,2013A&A...556A..63J}. Therefore, we adopt $\beta=2$ throughout our analysis.

The initial step in the analysis involves converting the Herschel SPIRE maps (250, 350, and 500~$\mu$m) from MJy~sr$^{-1}$ to Jy~pixel$^{-1}$, to match the unit system of the PACS (70 and 160~$\mu$m) images. Following this, the 70, 160, 250, and 350~$\mu$m images are convolved and regridded to the resolution ($35.7''$) and pixel scale ($14''$) of the 500~$\mu$m map, which has the lowest angular resolution among the bands. The convolution is performed using the kernels provided by \citet{2011PASP..123.1218A}. The processed images are then used to perform pixel-by-pixel spectral energy distribution (SED) fitting with the modified blackbody model described above.

The modified blackbody model is fitted to the data points using a non-linear least-squares algorithm, with the dust temperature, $T_d$, and column density, $N(H_2)$, treated as free parameters. An uncertainty of $15\%$ is adopted for the background-subtracted flux densities \citep{2013A&A...551A..98L}. The inclusion of the $70~\mu$m data resulted in poor greybody fitting as indicated by reduced $\chi^2$ square values, see Figure~\ref{fig:4}. Therefore, the $70~\mu$m band was excluded from the SED fitting procedure. This is because the emission at $70~\mu$m is optically thick and is substantially contaminated by warm dust components, which cannot be adequately represented by a single-temperature greybody model \citep{2010A&A...518L..98P,2016MNRAS.456.2425V}. The resulting maps of column density and dust temperature are shown in Figure~\ref{fig:5}. The dust temperature map shows temperatures ranging from 20 to 60~K, with the warmest regions coinciding with the VLA sources. The corresponding column density map reveals a prominent dense clump encompassing the \hii regions, together with an elongated structure extending in the east-west direction. The highest column density of $2.6 \times 10^{23}~\mathrm{cm}^{-2}$, is observed toward the VLA sources. These dust temperatures and column densities are consistent with previous studies of massive star-forming regions \citep{2015A&A...574A.143M,2022MNRAS.514.6038Z}.

Using the column density map derived from the modified blackbody fits, we estimate the mass and average volume density of the identified clump. The total column density integrated over the clump is $\sum N(\mathrm{H}_2) = 9.94 \times 10^{24}~\mathrm{cm}^{-2}$, obtained by summing over 780 pixels. The physical area of a single pixel is estimated using the adopted distance of 3.3~kpc, corresponding to a pixel scale of $14''$, yielding $A_{\mathrm{pix}} = 4.78 \times 10^{35}~\mathrm{cm}^2$. The clump mass is then estimated using
\begin{equation}
M_{\mathrm{clump}} = \mu_{\mathrm{H}_2} \, m_{\mathrm{H}} \, A_{\mathrm{pix}} \sum N(\mathrm{H}_2),
\end{equation}
where $\mu_{\mathrm{H}_2} = 2.8$ is the mean molecular weight per hydrogen molecule and $m_{\mathrm{H}} = 1.67 \times 10^{-24}~\mathrm{g}$ is the mass of a hydrogen atom. This yields a clump mass of $M_{\mathrm{clump}} \approx 1.1 \times 10^{4}~M_\odot$.

The volume-averaged number density is estimated assuming a spherical geometry with an effective radius of $93.98''$, corresponding to $r = 4.64 \times 10^{18}~\mathrm{cm}$. The number density is estimated using
\begin{equation}
n_{\mathrm{H}_2} = \frac{3M_{\mathrm{clump}}}{4\pi r^3 \mu_{\mathrm{H}_2} m_{\mathrm{H}}},
\end{equation}
resulting in $n_{{H}_2} \approx 1.1 \times 10^{4}~\mathrm{cm}^{-3}$. These values are consistent with typical properties of massive star-forming clumps \citep{1994ApJ...428..693W,2007ARA&A..45..339B}.

\subsection{Probability Distribution Function}

\begin{figure}
    \centering
    \includegraphics[width=\columnwidth]{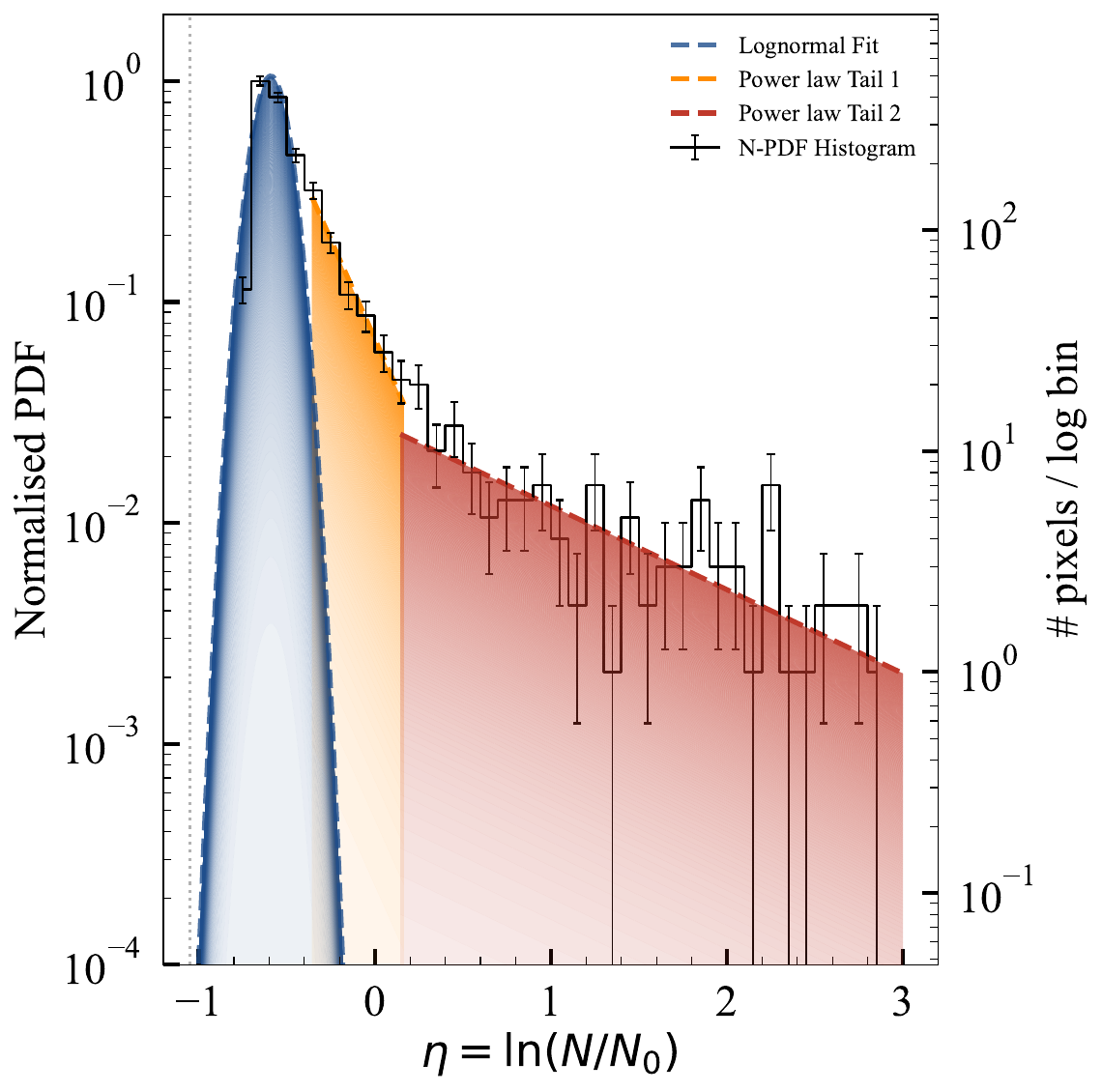}
    \caption{Normalized column density probability distribution function (N-PDF) of the background-subtracted cloud. The black lines represent the observed N-PDF with Poisson error bars, while the right-hand axis indicates the number of pixels per logarithmic column density bin. The blue dashed curve shows the best-fit lognormal component, whereas the orange and red dashed curves represent the first and second power-law tails, respectively. The shaded regions illustrate the individual fitted components. The transition from the lognormal distribution to the first power-law tail occurs at $DP_1=-0.35$, while a second break at $DP_2=0.15$ marks the onset of the shallower high-column-density tail.}
    \label{fig:6}
\end{figure}

The column density map derived from the modified blackbody fitting also enables a statistical characterization of the cloud structure. To investigate the relative roles of turbulence, gravity, and stellar feedback in shaping the molecular cloud, we constructed the column-density probability distribution function (N-PDF). The N-PDF was constructed using the column density map of the RAFGL2591 star-forming region after subtracting the diffuse background emission (Figure~\ref{fig:6}). Previous studies have demonstrated that N-PDFs provide a powerful diagnostic of the interplay between turbulence, gravity, magnetic fields, and stellar feedback in molecular clouds, with these processes commonly manifested through a lognormal distribution at low column densities and one or more power-law tails at higher column densities \citep{2014ApJ...781...91G,2015A&A...575A..79S}. We fitted the observed N-PDF with a lognormal function and two power-law components using the grid-search technique described by \citet{2018ApJ...859..162C}, where the transition points between successive components were determined by minimizing the global sum of squared residuals.

The best-fit lognormal component has $\mu=-0.59\pm0.02$ and $\sigma=0.10\pm0.03$. The two deviation points occur at $-0.35$ and $0.15$, corresponding to the transitions from the lognormal component to the first power-law tail and from the first to the second power-law tail, respectively. The first power-law tail has a slope of $s_1=-4.13\pm0.37$, while the second, higher-column-density tail is significantly shallower, with $s_2=-0.87\pm0.14$. Similar multiple power-law structures have been reported toward several active star-forming regions and are interpreted as signatures of the different physical processes that dominate these regions \citep{2015A&A...575A..79S,2022A&A...666A.165S}.

The presence of the first power-law tail indicates that self-gravity becomes important above the critical column density, marking the transition from a turbulence-dominated cloud to one undergoing gravitational collapse. Numerical simulations have shown that such power-law tails naturally develop as dense filaments and cores form within an initially turbulent medium \citep{2011MNRAS.416.1436B,2011ApJ...727L..20K}. The emergence of a second, considerably shallower power-law tail at the highest column densities suggests that additional physical mechanisms influence the densest gas. Similar high column densities have been attributed to continued gravitational concentration, compression by stellar feedback, and, in some cases, magnetic support \citep{2024MNRAS.528..432V}.

The N-PDF therefore supports the evolutionary picture inferred from the radio continuum and infrared observations. The cloud has evolved from a turbulence-dominated molecular clump into a gravity-dominated star-forming region, while the highest-density gas is now being further modified by feedback from embedded massive young stellar objects. The coexistence of a lognormal component together with two power-law tails indicates that RAFGL2591 is in a stage of clustered massive star formation, where turbulence, gravity, and stellar feedback collectively govern the observed cloud structure.

\section{Discussion} \label{sec:Discussion}

\subsection{Nature and Evolution of the Compact \hii Regions}

The RAFGL2591 region reveals an evolving, clustered environment characterized by multiple epochs of star formation occurring in close proximity. The derived physical parameters (See Table~\ref{Tab:1}) indicate that the detected radio sources are predominantly compact \hii regions. VLA~1 exhibits the highest degree of ionization among the sources. VLA~2 exhibits similar characteristics, although its lower ionizing luminosity suggests excitation by a slightly later B-type star. The physical properties of both sources are consistent with those expected for compact \hii regions \citep{2005IAUS..227..111K}. VLA~4 and VLA~5 are considerably weaker ionized sources. Their comparatively lower emission measures and electron densities suggest either ionization by later B-type stars or a more evolved evolutionary state in which the ionized gas has expanded. While both sources remain compact in appearance, their physical characteristics place them near the transition between dense compact \hii regions and more diffuse classical \hii regions \citep{2005IAUS..227..111K}. The fragmented morphology of VLA~5 observed at higher frequencies further suggests that its ionized gas distribution may be influenced by local density inhomogeneities or unresolved substructures.

The \hii regions (VLA~1-5) have linear sizes of approximately $0.01 - 0.06$ pc (Table~\ref{Tab:1}). The derived Str\"omgren radii and observed source sizes imply dynamical ages ranging from $\sim10^3$ to $10^4$ yr for the VLA sources (See~\ref{sec:emission from ionized gas}). However, these dynamical ages lead to the ultracompact \hii region lifetime problem \citep{1989ApJS...69..831W}. In the classical Str\"omgren framework, an \hii region forms at the Str\"omgren radius and subsequently expands due to the pressure difference between the ionized gas ($T_e \sim 10^4$ K) and the surrounding cold molecular material. The expansion proceeds at approximately the sound speed of the ionized gas ($\sim10$ km\,s$^{-1}$), resulting in compact regions rapidly evolving into larger classical \hii regions. If this process occurred unhindered, compact and ultracompact \hii regions would be observable only for a brief fraction of their lifetimes. Yet their abundance throughout the Galaxy indicates typical lifetimes of at least $10^5$ yr, substantially longer than their inferred dynamical ages \citep{2018MNRAS.478.3530D}. The discrepancy suggests that the compact radio sources in RAFGL2591 are unlikely to be freely expanding. Instead, their expansion is regulated by the dense molecular environment in which they are embedded, as evidenced by the high column density derived from the Herschel observations.

Additional confinement may arise from the clumpy nature of the natal molecular cloud. Numerical studies have shown that dense neutral condensations embedded within an expanding \hii region are continuously photoevaporated by the ionizing radiation field \citep{1995MNRAS.277..700D}. The resulting mass loading replenishes the ionized gas, maintaining high electron densities and emission measures over timescales much longer than predicted by simple expansion models \citep{2007ApJ...660L.141P}. This mechanism is particularly relevant in RAFGL2591, where the compact radio sources are embedded within a dense star-forming clump. Taken together, these considerations imply that the dynamical ages derived from the observed source sizes should be regarded as lower limits rather than true stellar ages.


\begin{table}[ht]
    \caption{Flux densities of VLA~3 at various bands used for R06 SED fitting}
    \label{Tab:2}
    \centering
    \footnotesize
    \setlength{\tabcolsep}{2.5pt}
    \renewcommand{\arraystretch}{0.9}
    \begin{tabular}{lccc}
        \hline
        Filter & Wavelength ($\mu$m) & Aperture ($''$) & Flux density (Jy) \\
        \hline
        UKIDSS J  & 1.2   & 2 & $0.14 \pm 0.01$ \tablenotemark{a} \\
        UKIDSS H  & 1.6   & 2 & $0.42 \pm 0.04$ \tablenotemark{a}\\
        2MASS K  & 2.1   & 4 & $2.30 \pm 0.23$ \tablenotemark{b}\\
        MSX A      & 8.2   & 18 & $313.7 \pm 4.1$ \tablenotemark{c}\\
        MSX C      & 12.1  & 18 & $568.0 \pm 5.0$ \tablenotemark{c}\\
        MSX D      & 14.6  & 18 & $798.4 \pm 6.1$ \tablenotemark{c}\\
        MSX E      & 21.3  & 18 & $1023.4 \pm 6.0$ \tablenotemark{c}\\
        IRAS 60    & 60    & 360 & $5314.0 \pm 318.8$ \tablenotemark{d}\\
        IRAS 100   & 100   & 360 & $5689.0 \pm 323.3$ \tablenotemark{d}\\
        PACS 70    & 70    & 12 & $5834.6 \pm 291.7$ \tablenotemark{e}\\
        PACS 160   & 160   & 24 & $4015.5 \pm 200.7$ \tablenotemark{e}\\
        SPIRE 250  & 250   & 36 & $1208.0 \pm 84.5$ \tablenotemark{e}\\
        SPIRE 350  & 350   & 48 & $522.5 \pm 36.5$ \tablenotemark{e}\\
        SPIRE 500  & 500   & 72 & $148.6 \pm 10.4$ \tablenotemark{e}\\
        JCMT W1    & 450   & 60 & $107 \pm 53$ \tablenotemark{f}\\
        JCMT W2    & 850   & 72 & $15 \pm 3$ \tablenotemark{f}\\
        \hline
    \end{tabular}
\smallskip

\tablenotetext{ }{$^b$ \citealt{2006AJ....131.1163S}\quad
$^c$ \citealt{1996AJ....112.2862E}\quad
$^d$ \citealt{2005ApJS..157..302M}\quad
$^{a,e}$ This work
$^f$ \citealt{2008ApJS..175..277D}}
    
\end{table}



\begin{table*}[ht]
\centering
\caption{Derived stellar parameters for VLA~3 from SED fitting.}
\label{Tab:3}
\begin{tabular}{l c c c c c c c c}\hline
Source & $\chi^2$ & $M_\odot$ & $T_{\rm eff}$ (K) & $L_\odot$ $(10^4)$  & $M_{\rm disk}$ $(10^{-1}$ $M_\odot$) & Age ($10^{3}$~yr) & \textit{i}(degree) \\
\hline
VLA~3 Best Fit & $2.79$ & $25.9$ & $8020$ & $9.20$ & $1.63$ & $3.52$ & $41.4^\circ$ \\
VLA~3 Range    & $2.79$-$6.66$ & $19.8$-$33.7$ & $4811$-$11220$ & $2.87$-$9.36$ & $0.9$-$1.63$ & $1.54$-$7.59$ & $31.7^\circ$-$63.2^\circ$ \\
\hline
\end{tabular}
\end{table*}


\subsection{The Massive Protostar VLA~3} 

While the other VLA sources represent the more evolved members of the cluster, VLA 3 dominates the overall spectral energy distribution (SED) \citep{2013A&A...551A..43J}. To investigate its physical properties and evolutionary stage, we fitted its SED using the radiative transfer models developed by \defcitealias{2006ApJS..167..256R}{R06}\citet{2006ApJS..167..256R}, hereafter \citetalias{2006ApJS..167..256R}. We note that radiative transfer modeling of VLA3 was also carried out by \citet{2013A&A...551A..43J}, and a comparison is carried out later in this section.

The \citetalias{2006ApJS..167..256R} model grid consists of 20,000 two-dimensional axisymmetric radiative transfer models spanning a wide range of stellar masses and evolutionary stages. Each model includes a central star surrounded by a flared accretion disc, an infalling envelope, bipolar outflow cavities, and an ambient medium. The grid encompasses evolutionary stages ranging from deeply embedded Class~0/1 young stellar objects (YSOs) to more evolved pre-main-sequence and main-sequence stars. 

We have utilized the UKIDSS J and H-band images to estimate the flux densities of VLA~3 in these bands, as they provide higher resolution than the corresponding 2MASS images. The flux densities were derived by scaling the UKIDSS measurements of bright stars in the field with the corresponding 2MASS fluxes. For the K band, we used the 2MASS image as the UKIDSS K-band image is saturated. Since VLA~3 is not an isolated source and is located in a complex environment containing other massive protostars and \hii regions, the flux densities measured with relatively large apertures may include contributions from nearby sources. Therefore, in the SED modelling, flux densities measured using apertures larger than $5''$ were treated as upper limits. We also employ the flux measurements derived from the ISO-SWS spectrum for comparison with the photometric flux densities \citep{2003ApJS..147..379S}. Considering that the ISO-SWS rectangular apertures are relatively large ($14''\times20''$ to $20''\times33''$), they can be treated as upper limits. These spectroscopic measurements were not included in the SED fitting, as the \citetalias{2006ApJS..167..256R} models are designed to fit photometric flux densities measured within defined circular apertures and do not account for the wavelength-dependent slit apertures of spectroscopic observations. The ISO-SWS fluxes are therefore shown separately for comparison. The background-subtracted flux measurements from near- and mid-infrared wavelengths are listed in Table~\ref{Tab:2} and were fitted with the SED fitting tool.

\begin{figure}
    \centering
    \includegraphics[width=0.95\columnwidth]{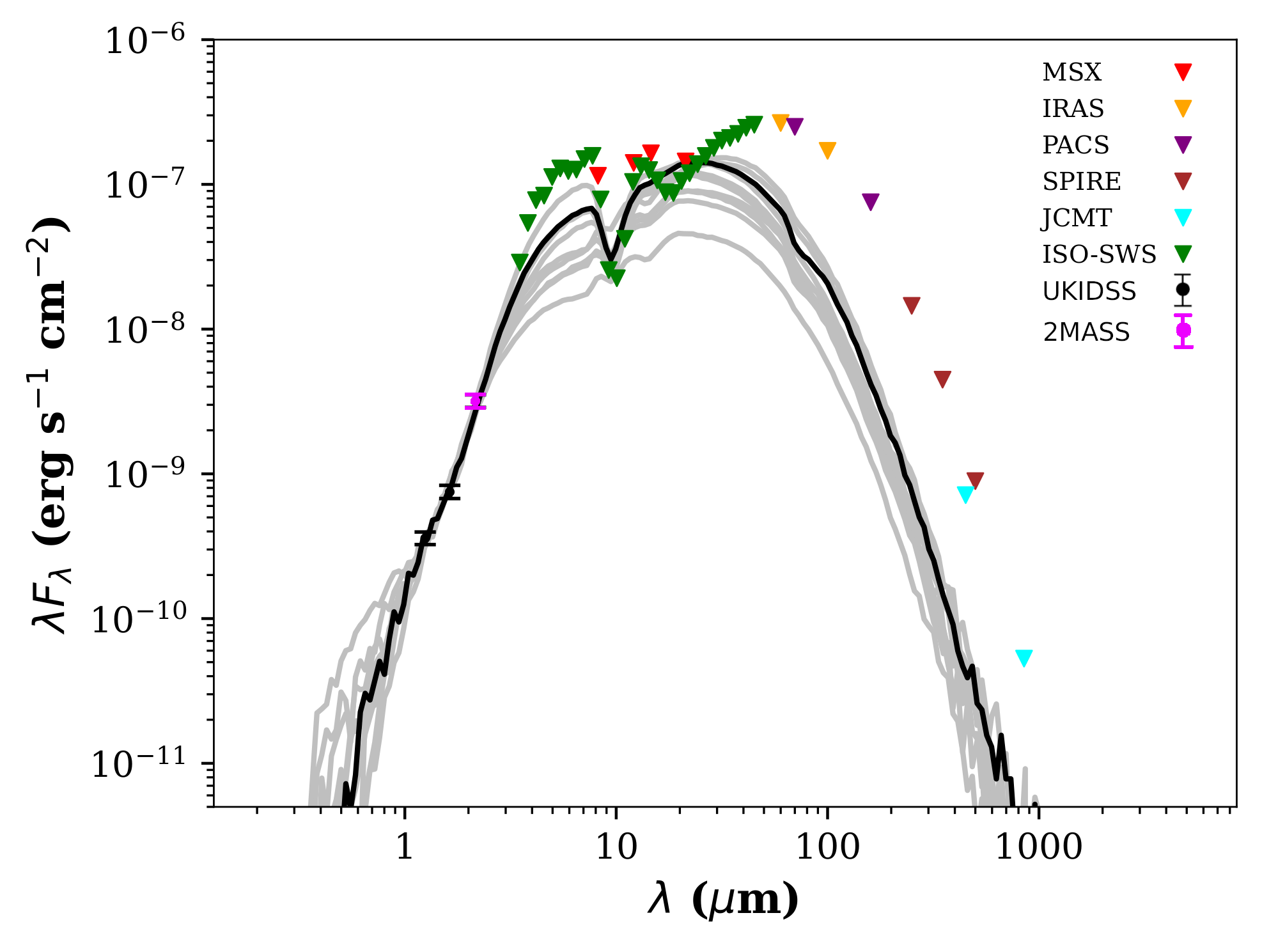}
    \caption{R06 SED models for VLA~3. Black circles depict flux densities, black triangles show the upper limits used in fitting. The black curve is the best-fit model, and the grey curves are the subsequent good fits. Circles depict data points, whereas triangles show the upper limits. Green triangles show ISO fluxes excluded from the fitting \citep{2003ApJS..147..379S}.}
    \label{fig:7}
\end{figure}

Figure~\ref{fig:7} displays the observed SED together with the ten best-fitting models, with the corresponding model parameters summarized in Table~\ref{Tab:3}. For VLA~3, our best-fitting SED model yields a stellar mass of $\sim26~M_\odot$, a bolometric luminosity of $9.20\times10^{4}~L_\odot$, and a stellar temperature of $T_{\star}=8020$~K. These values can be compared with earlier studies, which estimated a central protostellar mass of $\sim40~M_\odot$ and a bolometric luminosity of $\sim2\times10^{5}~L_\odot$ \citep{2012ApJ...745..191S,2012ApJ...753...34J}. We note that \citet{2013A&A...551A..43J} obtained a similar luminosity of $2.3\times10^{5}~L_\odot$ from the model. The temperature of the protostar was estimated as $T_{\star}=13,000$~K.

The differences between these estimates depends on spatial resolution and modeling assumptions. SED fitting treats the observed emission in terms of a central heating source embedded within a circumstellar density structure, while the relatively low-resolution far-infrared data can include emission from the surrounding envelope and unresolved components of the inner cluster. Thus, the stellar mass and luminosity inferred from the integrated SED may not directly correspond to the dynamical mass of a single protostar. In our SED, the low resolution flux densities are treated as upper limits, thus giving a lower estimate of protostellar mass of $\sim26~M_\odot$. Using high-resolution observations, \citet{2021A&A...655A..84S} derived a mass of $10.3\pm1.8~M_\odot$ for VLA~3. 

Our best-fitting model provides an inclination of $41.4^\circ$ while \citet{2013A&A...551A..43J} obtained inclinations of $59^\circ$ and $46^\circ$ for their envelope-with-disk and envelope-without-disk models, respectively. However, their $\chi^2$ analysis showed that the inclination was not tightly constrained and was partially degenerate with the cavity half-opening angle. Previous studies estimated inclinations of $30^\circ$ \citep{2006A&A...447.1011V} and $20^\circ$ \citep{2012ApJ...753...34J}.

\subsection{Evolutionary Scenario for RAFGL2591}
By utilising multi-wavelength observations, we can construct a comprehensive, unified evolutionary scenario for the RAFGL2591 region. RAFGL2591 is evidently a deeply embedded, dynamically evolving protocluster. The structural and kinematic properties of this region provide observational support for the disk-mediated accretion and competitive accretion models of high-mass star formation, while challenging the simple monolithic core collapse model \citep{2001MNRAS.323..785B, 2002Natur.416...59M}. In our proposed scenario, the entire parsec-scale molecular clump underwent initial gravitational collapse, funnelling vast quantities of gas toward the central gravitational potential well. The older, slightly less massive members of this cluster, represented by VLA~1 and VLA~2, formed earlier. Having already reached the ZAMS as early B-type stars, they have mostly ceased their phase of active accretion and are now dominating their immediate surroundings via photoionization. However, their resulting \hii regions remain compact, tightly constrained by the turbulent pressure of the remaining natal cloud and the continuous mass-loading resulting from the photoevaporation of adjacent dense molecular clumps.

This evolutionary picture is supported by the observed column density probability distribution function. The presence of a lognormal component at low column densities indicates that the cloud was initially shaped by supersonic turbulence, whereas the emergence of two distinct power-law tails demonstrates that self-gravity has become the dominant driver of the cloud evolution at progressively higher densities. The second, shallower power-law tail further suggests that the densest gas is no longer governed solely by gravitational collapse, but is also being modified by feedback from embedded massive young stellar objects. The coexistence of a lognormal distribution with two power-law tails therefore implies that RAFGL2591 has evolved from a turbulence-dominated molecular clump into a gravity-dominated, clustered massive star-forming region, where turbulence, self-gravity, and stellar feedback collectively regulate the observed cloud structure.

VLA~3 is the youngest, most massive, and most active member of the cluster, and dominates the region's bolometric luminosity. \citet{2021A&A...655A..84S} suggested that its massive accretion disk may be gravitationally unstable and fragment into multiple sub-solar-mass companion cores within the inner 1000 au, potentially facilitating continued accretion. In this context, we note that a fraction of this infalling material is expected to be ejected through magneto-centrifugal processes, potentially giving rise to the jet traced by the GMRT.

The precession of the jet \citep{2023MNRAS.525.2172C} is likely to be the outcome of the disk precession that is gravitationally perturbed by the tidal interactions from the orbiting companion fragments. When this highly collimated jet finally impacts the dense, unperturbed interstellar medium at parsec scales, the terminal shocks trigger Diffusive Shock Acceleration. Electrons are accelerated to relativistic velocities, producing non-thermal synchrotron emission in the western GMRT-2, while the eastern GMRT-1 lobe radiates thermally due to radiative cooling \citep{2023MNRAS.525.2172C}. Meanwhile, the UV photons produced by the central star escape through these outflow cavities, ionizing the base of the jet and creating the free-free radio continuum core observed by the VLA. RAFGL2591 provides evidence that the formation of high-mass stars is closely linked to clustered, disk-mediated accretion processes.

\section{Conclusion} \label{sec:Conclusion}

We present a multiwavelength study of the massive star-forming region RAFGL2591 by combining GMRT radio continuum observations with archival VLA, UKIRT, and \textit{Herschel} data. Our main conclusions are summarized below:

1. We use the GMRT 1280~MHz radio observations to characterize the physical properties of the \hii regions and compare the derived properties with those reported from previous VLA studies. The derived emission measures, electron densities, and Lyman continuum photon fluxes indicate that these compact H\,\textsc{ii} regions are powered by embedded early B-type stars.

2. The estimated dynamical ages of the compact H\,\textsc{ii} regions are of the order of $\sim10^{3}$--$10^{4}$~yr, suggesting that they represent a very young population of massive stars. Their compact morphologies are likely due to the dense molecular environment surrounding the ionized regions.

3. Modified blackbody fitting to the \textit{Herschel} far-infrared data yields a peak molecular hydrogen column density of $\sim2.6\times10^{23}$~cm$^{-2}$, dust temperatures ranging from 20 to 60~K, a clump mass of $\sim1.1\times10^{4}$~M$_\odot$, and an average volume density of $\sim1.1\times10^{4}$~cm$^{-3}$, confirming that RAFGL2591 is embedded within a massive and dense molecular cloud capable of sustaining ongoing high-mass star formation.

4. The column density probability distribution function (N-PDF) exhibits a lognormal distribution at low column densities, together with two distinct power-law tails at higher column densities. The best-fit parameters ($\mu=-0.59\pm0.02$, $\sigma=0.10\pm0.03$) and power-law slopes ($s_1=-4.13\pm0.37$ and $s_2=-0.87\pm0.14$) indicate that RAFGL2591 has evolved from a turbulence-dominated molecular cloud to a gravity-dominated star-forming region. The shallower second power-law tail further suggests that the highest-density gas is being modified by ongoing stellar feedback associated with the embedded massive young stellar objects and compact H\,\textsc{ii} regions.

5. Spectral energy distribution modelling identifies VLA~3 as the dominant massive young stellar object in the region, with a stellar mass of $\sim26$~M$_\odot$ and a bolometric luminosity of $\sim9.20\times10^{4}$~L$_\odot$. The source remains deeply embedded within its natal envelope, indicating that significant accretion is still ongoing.

6. The simultaneous presence of compact H\,\textsc{ii} regions, an actively accreting massive protostar, and a collimated radio jet demonstrates that ionization, accretion, and outflow activity can coexist during the early stages of massive star formation. The observed combination of embedded massive stars, compact H\,\textsc{ii} regions, protostellar jets, and dense molecular material highlights RAFGL2591 as a dynamically evolving protocluster.

\section{Acknowledgements}

We thank the staff of the Giant Metrewave Radio Telescope (GMRT) for making these observations possible. The GMRT is operated by the National Centre for Radio Astrophysics (NCRA) of the Tata Institute of Fundamental Research (TIFR). We also thank the staff of Karl G. Jansky Very
Large Array (VLA), which made the radio observations possible. The National Radio Astronomy Observatory is a facility of the National Science Foundation operated under a cooperative agreement by Associated Universities, Inc. This research has made use of images from the \textit{Herschel Space Observatory}, an ESA space observatory with science instruments provided by European-led Principal Investigator consortia and with important participation from NASA. We thank the United Kingdom Infrared Telescope (UKIRT) and, when (some of) the data reported here were acquired, UKIRT was operated by the Joint Astronomy Centre on behalf of the Science and Technology Facilities Council of the U.K.

\facilities{GMRT, EVLA, UKIRT, Herschel}

\bibliography{sample701}{}
\bibliographystyle{aasjournal}




\end{document}